\documentclass[aps,pra,superscriptaddress,longbibliography,nofootinbib]{revtex4-2}

\usepackage{lineno}
\usepackage{comment}
\usepackage{amsmath}
\usepackage{graphicx}
\usepackage{siunitx}
\usepackage{xspace}
\usepackage{booktabs}

\DeclareSIUnit{\dB}{dB}
\DeclareSIUnit{\rad}{rad}

\usepackage[utf8]{inputenc}
\usepackage[colorlinks=true,allcolors=blue]{hyperref}
\usepackage{subcaption} 
\usepackage{xcolor}
\usepackage[normalem]{ulem}
\usepackage{todonotes}
\usepackage{enumerate}
\usepackage{float}

\newcommand{\tfqkd}{TF-QKD\xspace}

\newcommand{\qber}{QBER\xspace}
\newcommand{\plob}{PLOB\xspace}

\newcommand{\OPLL}{OPLL\xspace}

\begin{document}

%\preprint{}

\title{Practical phase-noise considerations for deployed twin-field quantum key distribution}

\author{Hilma Karlsson}
\email{hilmak@kth.se}
\author{Vaishali Adya}

%\affiliation{Department of Applied Physics, KTH Royal Institute of Technology, Roslagstullsbacken 21, Stockholm SE-106 91, Sweden}

\author{Giulio Foletto}
\author{Katia Gallo}

%\affiliation{Department of Physics, KTH Royal Institute of Technology, Roslagstullsbacken 21, Stockholm SE-106 91, Sweden}
\affiliation{School of Engineering Sciences, KTH Royal Institute of Technology, Roslagstullsbacken 21, Stockholm SE-106 91, Sweden}

\date{\today}

\begin{abstract}
Twin-field quantum key distribution (\tfqkd) allows a repeater-like rate-distance scaling by interfering phase-coherent weak fields at an intermediate node. Yet, its performance in deployed fibers is limited predominantly by optical phase noise. In this work, we report a systematic characterization of the optical stabilization chain required for field-deployed TF-QKD, with: (i) frequency stabilization of a primary laser to a passive fiber frequency reference; (ii) optical phase locking of a remote secondary laser to the primary one through an acousto-optically actuated loop; and (iii) active stabilization of the propagation channels. 
We evaluate the complete chain over symmetric and asymmetric fiber spools and over an asymmetric deployed configuration with a total path length of \SI{160}{\kilo\metre}. In-loop frequency stabilization suppresses the primary-laser phase-noise power spectral density to \SI{6.2e-15}{\radian\squared\per\hertz} at \SI{1}{\kilo\hertz}, and laser and channel stabilization of the complete system reduces the interferometric phase standard deviation from approximately \SI{0.88}{\radian} to below \SI{0.063}{\radian}, corresponding to a predicted phase-noise contribution to the quantum bit error rate below \SI{0.1}{\percent}. Our measurements show how link asymmetry converts residual primary laser frequency noise into differential phase noise and that propagation noise remains the dominant contribution to the total end-to-end variance in our system. The architecture uses a fiber frequency reference rather than conventionally used ultra-low-expansion cavity and drives the optical actuators by direct digital RF synthesis, yielding a compact system compatible with existing telecom infrastructure. Finally, using an analytical model of the sending-or-not-sending protocol with decoy states and accounting for finite-size effects, we outline the secret key rates to be expected when the stabilization chain is extended to a complete field implementation.
\end{abstract}

\maketitle

\section{Introduction}

Quantum key distribution (QKD) enables two remote users to establish cryptographic keys with security rooted in quantum mechanics rather than in computational assumptions \cite{Bennett1984,Ekert1991,Gisin2002,Scarani2009,Lo2014,Xu2020RMP,Pirandola2020AOP}. However, in optical fiber implementations, photon loss grows exponentially over distance and quantum states cannot be noiselessly amplified without quantum repeaters, a technology that is yet to become practical \cite{briegel_quantum_repeaters}. The repeater-free secret key capacity of a channel is bounded by the Pirandola-Laurenza-Ottaviani-Banchi (\plob) limit to $K\leq -\log_2(1-\eta)$ secret bits per optical mode, where $\eta$ is the end-to-end system transmittance \cite{Pirandola2017PLOB}. At high loss, this bound scales linearly with $\eta$, which strongly constrains the maximum tolerable distance of a direct QKD connection. 

\begin{figure}[H]
    \centering
    \includegraphics[width=0.65\linewidth]{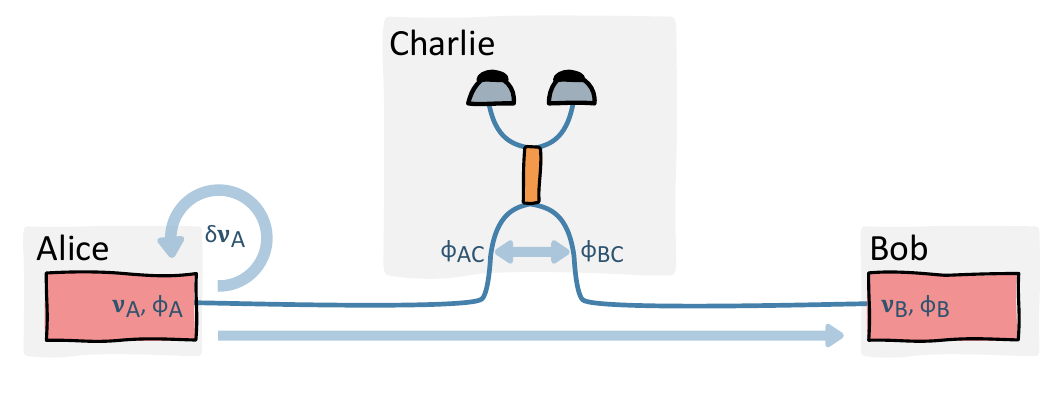}
    \caption{General scheme of operation of \tfqkd. The users (Alice and Bob) encode their bits in the phase of optical fields from local lasers with equal frequencies ($\nu_{A}=\nu_{B}$) and attenuated to single photon level. The resulting weak coherent states are sent to the central node (Charlie) where they interfere and are detected by single-photon detectors. $\nu_{i}, \phi_{i}$ are the optical frequency and phase of Alice (i=A) and Bob's (i=B) laser, respectively, and $\phi_{AC}$ and $\phi_{BC}$ are the accumulated phase contributions from the channel between the users and Charlie. The blue arrows mark coherence-preserving systems needed to run the protocol.}
    \label{fig:gen_tfqkd}
\end{figure}

The twin-field QKD protocol (\tfqkd) was introduced to overcome this rate-to-distance bottleneck without the use of quantum repeaters or trusted relays \cite{Lucamarini2018}. In this protocol, two transmitters (Alice and Bob) prepare weak coherent optical fields with a well-controlled relative phase and send them to an intermediate measurement station (Charlie), where single photon interference at a 50:50 beam splitter provides the necessary information for key generation (Fig.~\ref{fig:gen_tfqkd}). The rate advantage arises because each quantum state travels approximately half the total Alice–Bob distance, leading to the idealized $\sqrt{\eta}$ scaling.

Subsequent \tfqkd variants, such as phase-matching QKD, no-post-selection phase \tfqkd and sending-not-sending (SNS) \tfqkd \cite{Ma2018PMQKD,Wang2018SNS,Curty2019,Yu2019SNSPractice,Jiang2019SNSSecurity,Xu2020AOPP,Jiang2020Zigzag,Hu2022Universal}, have established complete security proofs for general attacks and improved experimental performance. Notably, experimental demonstrations have reached distances of \SI{1002}{\kilo\meter} \cite{liu_experimental_2023}.
\tfqkd, however, is based on the critical requirement that the optical pulses generated by Alice's and Bob's distant lasers are mutually phase-coherent, and that this coherence is preserved along their independent transmission paths to Charlie. 
Optical pulses transmitted through optical fibers pick up phase changes from the environment which alters the refractive index of the fiber. In Fig \ref{fig:gen_tfqkd}, the phase contribution from the fiber channels AC and AB are marked as $\phi_{AC}$ and $\phi_{BC}$. To preserve the differential optical path fluctuation, ($\phi_{AC}-\phi_{BC}$), of the two transmission channels AC and BC, previous demonstrations used time-multiplexed classical pulses with quantum signals to measure and correct fiber-induced phase drifts \cite{Minder2019, Wang2019PRX}. Alternatively, dual-band stabilization uses a bright auxiliary wavelength-multiplexed reference to sense and correct fiber noise while the quantum channel remains at the single-photon level \cite{ Pittaluga2021DualBand}. Moreover, frequency-metrology methods have enabled simultaneous phase transfer and secret key streaming over \SI{206}{\kilo\metre} of deployed fiber, reducing the quantum bit error rate (QBER) induced by channel phase-noise to below \SI{1}{\percent} \cite{Clivati2022}.

Owing to e.g. environmental perturbations, lasers exhibit frequency fluctuations and long-term frequency drifts ($\delta\nu_{A} , \delta\nu_{B} $). In \tfqkd demonstrations, secondary-laser stabilization has been used to minimize the phase and frequency differences ($\phi_{A}-\phi_{B}$ and $\nu_{A}-\nu_{B}$). Relative frequency stabilization between the lasers has been achieved via laser injection-locking \cite{Liu2021Field} or optical phase-lock loops (\OPLL) \cite{Fang2020,Wang2022NatPhotonics,Chen2022Vibration,Liu2023PRL} with  Alice's laser acting as the primary source\cite{Chen2022Vibration}, or introducing a separate primary laser placed at the central node Charlie \cite{Fang2020, Pittaluga2021DualBand, Liu2023PRL}. The lasers are typically connected through a separate service fiber following the quantum channel, but demonstrations with independent lasers have also been realized \cite{Chen2020PRL, Chen2021Deployed}.
Maintaining phase and frequency fluctuations of the primary laser is particularly relevant when Alice’s laser serves as the primary one, since Bob’s laser is then phase-locked to a time-delayed copy of Alice’s optical field. Consequently, prior demonstrations have employed ultra-low-noise primary lasers stabilized either to ultra-low-expansion (ULE) cavities \cite{Chen2020PRL,Liu2023PRL,Chen2021Deployed, Clivati2022} or to local molecular frequency references \cite{chen_twin-field_2023}. However, these precise metrology approaches introduce considerable complexity and cost. 

Moreover, depending on the network topology, the two phase noise contributions, from the laser and fiber channels, affect the residual phase error differently and the stabilization system must be optimized accordingly. Greater asymmetry between the user channels (AC and BC in Fig \ref{fig:gen_tfqkd}) amplifies the laser phase-noise contribution. However, in deployed networks, environmental noise is typically dominant and tends to be the performance-limiting factor \cite{bertaina_phase_noise_2024}. The frequency stability afforded by an ULE cavity therefore often exceeds the \tfqkd coherence demand.

In this work, we present a fiber-delayed stabilized primary laser and validate its performance as a practical alternative to an ULE cavity or other precise metrology approaches \cite{Chen2020PRL,Liu2023PRL,Chen2021Deployed, Clivati2022,chen_twin-field_2023} in a deployed \tfqkd system.
We report on subsystem-resolved measurements isolating the different noise sources, and show how a fiber-delayed stabilized primary laser, a remote \OPLL, and differential-channel-phase control contribute to noise suppression in \tfqkd. We validate this in a deployed-fiber scenario representative of field conditions, where channel noise constitutes the dominant limitation.
The proposed approach reduces the implementation complexity of \tfqkd deployments without degrading the expected performance, verified by simulating the predicted \tfqkd secret key rates based on the measured residual phase error.

\section{Experimental architecture}
The blue arrows in Fig.~\ref{fig:gen_tfqkd} highlight three sources of phase noise that need to be suppressed, namely i) primary-laser frequency fluctuations ($\delta\nu_A$), ii) relative laser decoherence ($\nu_A-\nu_B$ and $\phi_A-\phi_B$), and iii) differential-channel-phase drift ($\phi_{AC}-\phi_{BC}$). 
In more concrete terms, we can write out each source's contribution to the relevant parameter in a \tfqkd realization, i.e. the differential phase $\Delta\phi(t)$ at the central node, as:

\begin{equation}
    \Delta\phi(t)=
    \phi_{A}(t-\tau_{AC})+\phi_{AC}(t)-\phi_{B}(t-\tau_{BC}) -\phi_{BC}(t),
    \label{eq:charlie_phase}
\end{equation}
where $\phi_A$ and $\phi_B$ are the phase terms acquired from the lasers, and $\phi_{AC}$ and $\phi_{AC}$ those acquired from the channels, here modeled as summed contributions at the end of the channel. $\tau_{AC (BC)}=\frac{nL_{AC(BC)}}{c}$ is the propagation delay from Alice (Bob) to Charlie along the distance $L_{AC(BC)}$. If we specifically look at a system with a primary laser placed at Alice, and with Bob's laser optically phase-locked to it, the phase contribution from Bob's laser can be estimated as:
\begin{equation}
    \phi_{B}(t-\tau_{BC})= \phi_{A}(t-\tau_{AB}-\tau_{BC})+\phi_{\mathrm{OPLL}}(t-\tau_{BC})+\phi_{AB}(t-\tau_{AB}).
    \label{eq:charlie_phase}
\end{equation}
with $\phi_{\mathrm{OPLL}}(t-\tau_{BC})$ coming from the OPLL stabilization of the secondary laser. If we also assume that the channel phase drift is slow relative to the delay time, and the service channel is impacted by the same phase drift as the signal channels, we can approximate $\phi_{AB}(t-\tau_{BC}) \simeq \phi_{AC}(t-\tau_{AC}-\tau_{BC})+\phi_{BC}(t-\tau_{BC})\simeq \phi_{AC}(t)+\phi_{BC}(t)$. We can then simplify the differential phase to 
\begin{equation}
    \Delta\phi(t)=
    \phi_{A}(t-\tau_{AC})-\phi_{A}(t-\tau_{AC}-2\tau_{BC})-\phi_{\mathrm{OPLL}}(t-\tau_{BC})-2\phi_{BC}(t).
    \label{eq:charlie_phase}
\end{equation}

The residual term at Charlie is then the difference between two delayed samples of the same field. 
If the transmission distance is balanced, the common primary laser noise is strongly rejected. In an asymmetric link, deployed or spooled, however, the length asymmetry converts residual laser frequency noise into differential phase noise. This noise is not suppressed by source locking because the differential-channel-phase drift ($\phi_{AC}-\phi_{BC}$) remains. Modeling of realistic \tfqkd\ systems therefore predicts that fiber stabilization controls the dominant decoherence, while primary laser stabilization becomes important as the path mismatch approaches or exceeds the laser coherence length \cite{bertaina_phase_noise_2024}. Stabilizing only the channels cannot correct for arbitrarily large source-frequency fluctuations, whereas stabilizing only the lasers cannot cancel environmental phase accumulation in fiber which is not common to the paths leading from Alice and Bob to Charlie.

The differential-phase-noise contributions can be studied also in the frequency domain. We can then write the power spectral density of the differential phase as
\begin{equation}
S_{\Delta\phi}^{\mathrm{laser}}(f)
= S_{\Delta\phi}^{\mathrm{laser}}(f)+S_{\Delta\phi}^{\mathrm{Channel}}(f)
=4\sin^2\!\bigl(\pi f2\tau_{BC}\bigr)S_{\phi,A}(f)
+S_{\phi,\mathrm{OPLL}}(f) + 2S_{\phi, BC}(f)
\label{eq:delay_conversion}
\end{equation}
with $S_{\phi,A}(f)$ being the power spectral density of the phase noise of the primary laser,  $S_{\phi,OPLL}(f)$ that of the OPLL, and $S_{\phi, BC}(f)$ that of the channel.

\begin{figure}[H]
    \centering
    \includegraphics[width=0.95\linewidth]{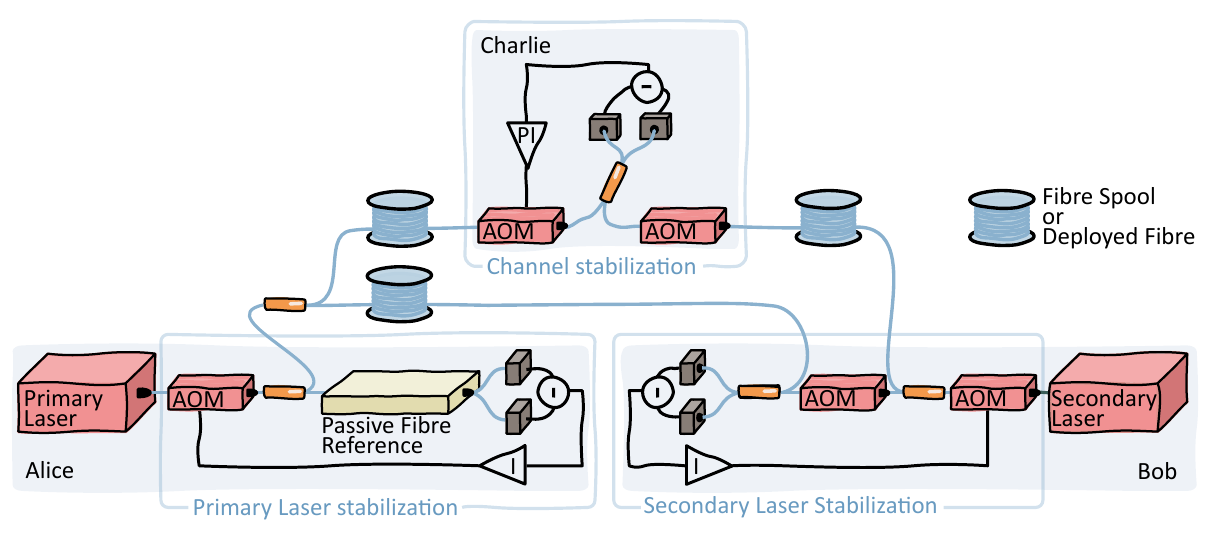}
    \caption{Generic schematics of the experimental setup. The primary laser (Alice) is stabilized to a fiber frequency reference using an acousto-optical modulator (AOM) as actuator. The light is split up and sent through fiber channels (either spools or deployed links depending on the experiment) to the interference point and to the secondary laser (Bob). At the secondary laser site, a beat note is detected between the incoming primary and the secondary laser in order to phase-lock them, using an AOM as an actuator. The part of the secondary laser light that is not used for the beat-note is sent, through another fiber link, to the interference point (Charlie). Before the interference point, AOMs stabilize the differential channel phase noise.}
    \label{fig:full_setup}
\end{figure}
In our setup, the three main noise sources discussed above and presented in Fig.~\ref{fig:gen_tfqkd} as blue arrows, are handled by separate stabilization systems, namely: i) a primary-laser frequency stabilization using an imbalanced fiber Mach-Zehnder (fMZI) reference at Alice, ii) an optical phase transfer to a remote secondary laser at Bob, and iii) a differential channel-phase stabilization at Charlie. 
A detailed scheme of the fully fiberised experiment is shown in Fig.~\ref{fig:full_setup}. The first laser, or primary laser, is located at Alice and is frequency-stabilized to a fiber frequency reference implemented with a delay line. In a QKD implementation this laser would be used both as frequency reference and as Alice's source of quantum states, after attenuation. The primary laser light is split, with one branch sent to Charlie and the other to Bob, where the secondary laser is located. It would be utilized as Bob's signal source and its field would be locked to the primary laser to Alice. At the central node (Charlie), light fields from the two lasers are interfered and, with AOMs acting as fast phase actuators, the differential phase at the interference point is kept constant. 

\subsection{Primary laser referenced to a fiber delay line}
A fiber-delay-line-based frequency reference leverages the differential propagation delay of an imbalanced interferometer to convert fluctuations of the laser optical frequency into a measurable phase difference at its output. This is realized by an imbalanced fMZI with an arm length difference $\Delta L$ yielding a group delay:
\begin{equation}
  \tau_{\mathrm{d}}=\frac{n_{\mathrm{g}}\Delta L}{c},
  \label{eq:delay}
\end{equation}
The presence of a slowly varying optical frequency change $\delta\nu$ from the laser corresponds to a differential phase change at the output of the fMZI, defined as:
\begin{equation}
  \delta\phi_{\mathrm{MZI}}\simeq 2\pi\tau_{\mathrm{d}}\,\delta\nu.
  \label{eq:discriminator}
\end{equation}
The resulting phase error can be fed back to an actuator controlling the laser frequency in order to suppress frequency noise within the controller bandwidth. Compared to a laser stabilization system with a rigid Fabry-Perot cavity manufactured from ULE glass as a frequency reference \cite{Rees_2022, kefelian_ultra_2009}, a fiber delay line is compact, alignment-free and can be built entirely from standard telecom components. Its ultimate frequency noise floor is set by the fundamental thermodynamic phase noise of the fiber and is more than sufficient for the coherence requirements of TF-QKD, despite this noise floor being above that of the best ULE cavities, which is bounded by the thermal and mechanical contribution of the cavity spacer. We substantiate this point with simulations of the achievable secret key rate, shown later in the paper.
The discriminator slope $\delta\phi_{\mathrm{MZI}}$ increases with the arm length difference $\Delta L$, while the frequency response is periodic with a free spectral range $1/\tau_{\mathrm{d}}$. Fiber thermorefractive and thermomechanical noise, environmental coupling, insertion loss, and delay in the feedback path set practical limits \cite{Sheard2006,kefelian_ultra_2009} and thus all need to be taken into consideration when designing the fiber frequency reference.

\begin{figure}[H]
    \centering
        \includegraphics[width=0.9\textwidth]{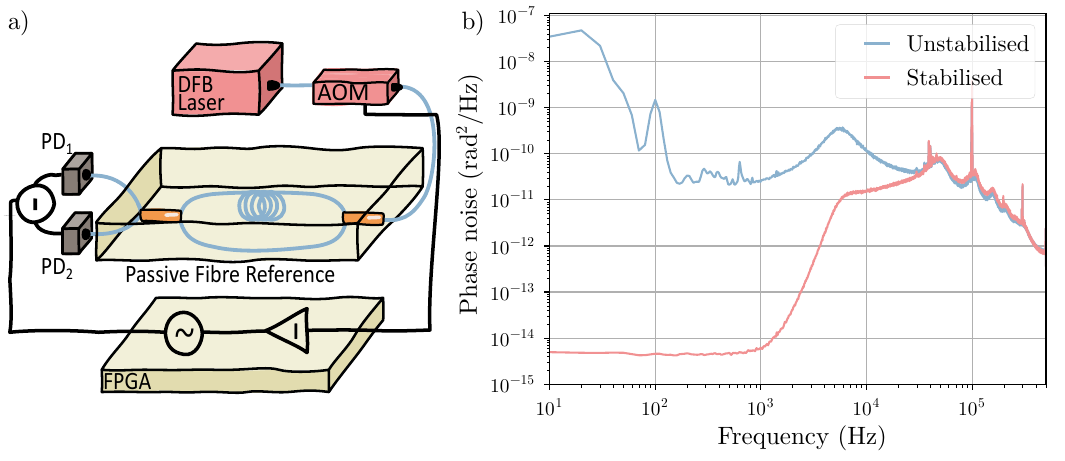}
    \caption{a) Experimental setup for frequency stabilization, consisting of a DFB laser at \SI{1545.30}{\nano\meter}, a fMZI with 25 m arm imbalance, fixed-gain amplified photodetectors, and a PI-controller. The control signal after the PI-controller is fed back to an AOM acting as an actuator in order to counteract the frequency fluctuations. The fMZI is placed in a customized \SI{10}{\milli\meter}-thick aluminum box. b) In-loop phase-noise power spectral density measurement of the free-running and stabilized laser, demonstrating effective noise suppression up to \SI{30}{\kilo\hertz}.}

    \label{fig:laser_setup}
\end{figure}

In our setup, the primary laser is a distributed feedback (DFB) laser (NKT Koheras ADJUSTIK X15) operated at \SI{1545.30}{\nano\metre}, with a nominal linewidth of approximately \SI{100}{\hertz}. Its field is stabilized using a \SI{25}{\metre}-imbalanced fMZI and the entire opto-electronic setup is shown in Fig.~\ref{fig:laser_setup}. The imbalance is chosen as a trade-off between discriminator gain, bandwidth, environmental noise coupling, and the intrinsic frequency noise floor. The fMZI is housed in a custom \SI{10}{\milli\metre}-thick, small-form-factor aluminum enclosure for thermal and acoustic isolation. Its two outputs are detected with two photodetectors (Thorlabs DET10D2) and subtracted in the FPGA (Liquid Instruments Moku:Pro). The resulting sign-sensitive error signal is filtered by a proportional-integral controller on the FPGA and applied through direct digital modulation of the \SI{200}{\mega\hertz} RF drive to an AOM in the primary-laser output path. The actuator therefore corrects the frequency and phase of the transmitted primary field without tuning the internal laser cavity. This is a significant advantage of the scheme, since it makes it compatible with lasers that do not offer external control of the cavity.

Fig.~\ref{fig:laser_setup} shows the in-loop phase noise power spectral density of the free-running and stabilized primary laser. The stabilized laser power spectral density reaches \SI{6.2e-15}{\radian\squared\per\hertz} at \SI{1}{\kilo\hertz}, more than three orders of magnitude below the free-running one. The suppression bandwidth is approximately \SI{30}{\kilo\hertz} and is limited by the control design and by an internal laser resonance near \SI{100}{\kilo\hertz}. In order to avoid noise amplification at higher frequencies, the laser controller was set using a \SI{55}{\kilo\hertz} integrator and a \SI{5}{\kilo\hertz} double integrator. Above the useful suppression band, the measured spectrum is limited by the characterization system, fiber noise, and the internal resonance. Cavity stabilized lasers can reach far higher stability, with fractional frequency instabilities of \num{8e-17} demonstrated using room-temperature ULE cavities \cite{hafner_8_2015}, and TF-QKD field demonstrations have typically relied on ULE referenced lasers with linewidths of the order of \SI{1}{\hertz} \cite{Chen2020PRL, Chen2021Deployed}. However, as shown in \ref{sec:deployed_config} and \ref{tab:stdresults} the residual phase error in our system is still dominated by channel noise even at the maximal 160 km path mismatch, for which the impact of the lasers noise is increased, because laser noise is amplified by path mismatch as seen in Eq.~\eqref{eq:charlie_phase}. Hence, further suppression of the primary laser noise would not measurably reduce the phase error contribution to the QBER.

\subsection{Secondary laser and fiber channel stabilization systems}
The secondary laser (\SI{1545.30}{\nano\meter}, NKT Koheras ADJUSTIK E15) is frequency-stabilized using an OPLL with an AOM acting as an actuator. Similar to the primary laser frequency stabilization, a servo bandwidth of \SI{50}{\kilo\hertz} was chosen to avoid noise amplification at the laser resonance. The noise spectrum of the locked beat-note reaches $\sim\SI{1.4e-6}{\radian\squared\per\hertz}$ at \SI{1}{\kilo\hertz}. Further description of the secondary laser stabilization can be found in App.~\ref{app:OPLL}.

Propagation through deployed and spooled fibers, ranging from \SI{10}{\kilo\metre} to \SI{160}{\kilo\metre}, imprints time-dependent phase noise arising from temperature drift, acoustic perturbations, and mechanical vibration. Two additional AOMs, one in each arm feeding Charlie, act as fast phase actuators, holding the differential phase ($\phi_{AC}-\phi_{BC}$) at the interference point constant within the servo bandwidth. This channel servo operates simultaneously with the two other stabilization systems.

\subsection{Measurement configurations}
For the experimental validation of the stabilization system required for \tfqkd, we perform a systematic analysis of phase noise from the primary laser to the full stabilization architecture using balanced and unbalanced fiber spools, and then repeat the measurements with looped deployed fibers and compensating spools.

The phase signal at Charlie is reconstructed from the power measured by a low-noise balanced photodetector (Femto HBPR Balanced Photoreceiver). All system measurements are made with the secondary laser stabilization engaged and compare the four scenarios reported in Tab.~\ref{tab:scenarios}.

\begin{table}[H]
\centering
\small
\setlength{\tabcolsep}{2pt}
\begin{ruledtabular}
\resizebox{\textwidth}{!}{%
\begin{tabular}{lcccc}
Scenario & 1 & 2 & 3 & 4 \\
\colrule
Primary laser stabilization & OFF  & ON & OFF & ON \\
Channel stabilization & OFF & OFF & ON & ON \\
\end{tabular}}
\end{ruledtabular}
\caption{Different scenarios of full-system measurement.}
\label{tab:scenarios}
\end{table}

This allows the source and channel contributions to be compared without changing the optical topology.

\subsection{Configuration with fiber spools}
The full stabilization system was first tested entirely in the laboratory using fiber spools. The service channel connects Alice and Bob and seeds Bob's secondary laser with light from Alice's primary laser. The two signal channels connect Alice and Bob to Charlie. In the symmetric configuration ($l_{AC}=l_{BC}$), the AC and BC channels consist of a \SI{10.1}{\kilo\metre}-long fiber spool, and the AB service channel of a \SI{20.8}{\kilo\metre}-long fiber spool. The measured losses of channel AC and BC are \SI{1.9}{\decibel} and \SI{1.8}{\decibel}, with optical powers at the interference point of approximately \SI{99.6}{\micro\watt} and \SI{160}{\micro\watt}, respectively.
In the asymmetric configuration, the AC channel is \SI{42.9}{\kilo\metre} long ($\SI{20.8}{\kilo\metre}+\SI{22.1}{\kilo\metre}$), the BC \SI{10.1}{\kilo\metre} long, and the AB service channel is \SI{55.25}{\kilo\metre} long (\SI{45.2}{\kilo\metre}+\SI{10.1}{\kilo\metre}). The measured losses are \SI{8.31}{\decibel}, \SI{11.5}{\decibel}, and \SI{1.8}{\decibel}, with optical powers at the interference point of approximately \SI{130}{\micro\watt} and \SI{160}{\micro\watt}. For both configurations, the optical powers at Charlie are kept unbalanced to improve the phase-readout signal-to-noise ratio.
% \SI{99.6}{\micro\watt},

\begin{figure}[H]
    \centering
    \includegraphics[width=\textwidth]{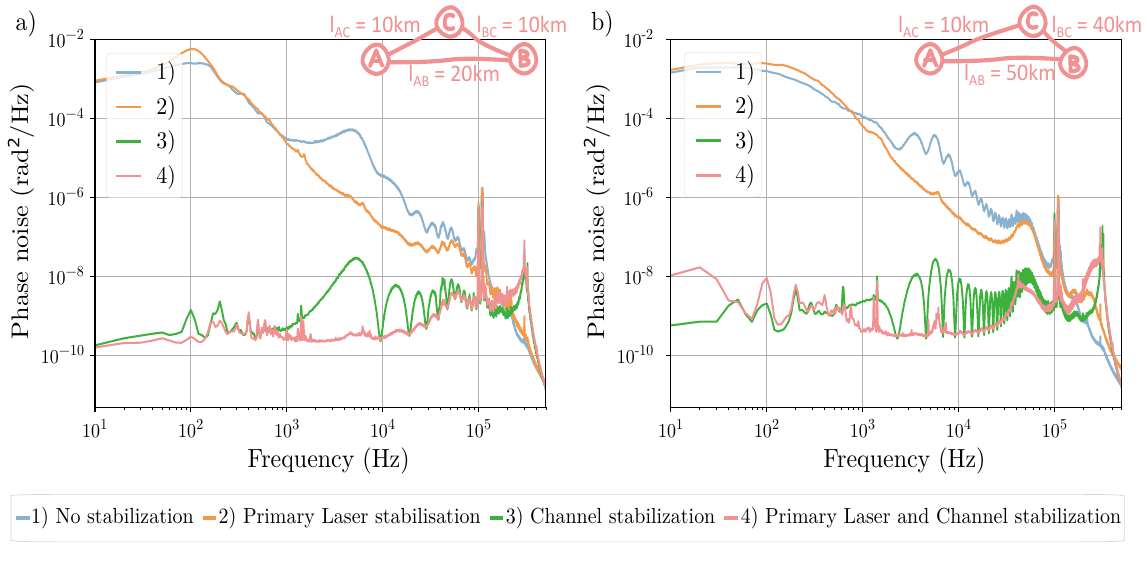}
    \caption{Phase noise characterization of a) symmetric systems with $l_{AC}=l_{BC}=$ \SI{10.05}{\kilo\meter} and b) asymmetric systems with $l_{AC}=$ \SI{42.9}{\kilo\meter}, $l_{BC}=$ \SI{10.05}{\kilo\meter}, and $l_{AB}=$ \SI{52.95}{\kilo\meter}. The blue, orange, green, and pink curves correspond to scenarios 1), 2), 3) and 4) in Tab.~\ref{tab:scenarios}, respectively. The phase-noise power spectral densities are averaged over three measurements, each \SI{30}{\second} long. }
    \label{fig:spool_comparison}
\end{figure}

Fig.~\ref{fig:spool_comparison} shows the phase-noise spectrum averaged over three \SI{30}{\second} measurements in the symmetric (Fig~\ref{fig:spool_comparison}a) and asymmetric (Fig~\ref{fig:spool_comparison}b) configurations. In both cases, the primary-field stabilization effectively suppresses phase noise in the region \SI{1}{\kilo\hertz}-\SI{60}{\kilo\hertz} with channel phase noise remaining the main noise source. The ripples seen in both graphs are the free spectral ranges (10.0kHz and 2.4kHz, respectively) of the interferometer created by the channel imbalances. In the symmetric case, primary-field and channel stabilization suppresses the spectrum to approximately \SI{2.5e-10}{\radian\squared\per\hertz} around \SI{1}{\kilo\hertz}, five orders of magnitude below the unstabilized scenario. Compared to the symmetric case, the asymmetric system is more sensitive to coupling of residual primary frequency noise through Eq.~\eqref{eq:delay_conversion}. 

For the asymmetric configuration in Fig.~\ref{fig:spool_comparison}b, primary-field and channel stabilization suppresses the spectrum to \SI{2.4e-9}{\radian\squared\per\hertz} and \SI{4.1e-10}{\radian\squared\per\hertz} at \SI{1}{\kilo\hertz}, i.e. more than five orders of magnitude below the unstabilized scenario. 
The phase standard deviation for the symmetric case is reduced from \SI{0.885}{\radian} without stabilization to \SI{0.048}{\radian} with the channel stabilization and \SI{0.050}{\radian} with both primary-field and channel stabilization enabled. For the asymmetric case, it is reduced from \SI{0.880}{\radian} without stabilization to \SI{0.050}{\radian} with the channel stabilization and \SI{0.063}{\radian} with both primary-field and channel stabilization enabled. We do not observe a reduction of the integrated variance when the primary lock is added, due to the stabilization system coupling harmonics of the internal \SI{100}{\kilo\hertz} laser resonance into the stabilized channel.

\subsection{Deployed fiber configurations}\label{sec:deployed_config}
%\hilmacom{To add: comment more on the differences between the measurement results: Spool vs deployed, lengths}
After establishing the phase characterization procedure with fiber spools, we replaced them with deployed fibers. We used links connecting our laboratory in the Albanova University Center to other locations in the Stockholm area in a looped configuration, so the entire experiment happened locally. However, our system did not exploit this in any way to simulate a remote deployment and thus has separate FPGAs for each node. We performed two sets of measurements on the deployed links, one with a 20~km-imbalance and one with maximum imbalance, namely 160~km with Alice and Charlie's nodes placed at the same location. The choice of large asymmetric placement of Charlie, close to the primary laser site, was deliberate to simulate a case where frequency stabilization of the primary laser field becomes more important, as seen in Eq.~\eqref{eq:delay_conversion}. Typical deployments feature balanced loss to better exploit the scaling advantage of TF-QKD, but scenarios of balanced loss and unbalanced delays are imaginable, for instance in all those cases in which attenuation does not grow uniformly with distance, such as in the presence of local imperfections, splices, or connectors.
We use a \SI{159.4}{\kilo\metre}-long deployed fiber loop as the service channel between Alice and Bob, a \SI{71.5}{\kilo\metre} deployed fiber loop for the path between Alice and Charlie, as well as a \SI{98.15}{\kilo\metre} fiber spool for the path between Bob and Charlie to match the total path length, with measured losses of approximately \SI{35.73}{\decibel}, \SI{30}{\decibel}, and \SI{21.61}{\decibel}, respectively. For the maximally asymmetric case, a \SI{1}{\meter}-long patch for the Alice-Charlie path was used and the shorter deployed fiber plus the fiber spool as the Bob-Charlie path. At the interference point, the optical powers were approximately \SI{388}{\nano\watt} and \SI{10}{\nano\watt} and were again kept unbalanced since the phase-readout signal-to-noise ratio was improved by increasing the fringe signal relative to the photodetector noise floor.
For the other case, the fiber spool was used as the Alice-Charlie path and the deployed fiber link for the Bob-Charlie path. At the interference point, the optical powers were approximately \SI{2.0}{\micro\watt} and \SI{0.3}{\micro\watt} and, similar as before, these were kept unbalanced to improve the phase-readout signal-to-noise ratio.  

\begin{figure}[H]
    \centering
    \includegraphics[width=0.5\linewidth]{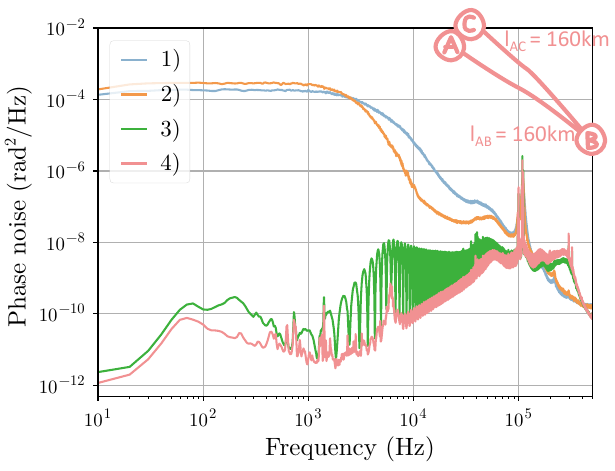}
    \caption{Phase noise characterization of deployed fiber system, for scenarios with 1) no stabilization, 2) primary-laser stabilized, 3) channel stabilized, and 4) primary-field and channel stabilized configurations. With primary-field and channel stabilization we reach \SI{6e-12}{\radian^2/\hertz} at \SI{1}{\kilo\hertz} Average of two measurements, each 30 s long.}
    \label{fig:deployed_psd}
\end{figure}

%\SI{40}{\micro\watt}, 
Fig.~\ref{fig:deployed_psd} shows the resulting phase-noise spectra for the deployed asymmetric link. Below approximately \SI{80}{\kilo\hertz}, primary frequency stabilization lowers the asymmetric link spectrum by nearly two orders of magnitude in the best records, consistent with conversion of residual frequency noise by the path mismatch. Near and above \SI{100}{\kilo\hertz}, however, the internal laser resonance and its coupling through the channel controller amplify the residual. This explains why the integrated phase standard deviation is not improved monotonically even when part of the spectrum is suppressed.  With primary-laser and channel stabilization activated, the spectrum is suppressed to \SI{5.8e-12}{\radian\squared\per\hertz} at \SI{1}{\kilo\hertz}, over \num{7} orders of magnitude below the unstabilized scenario 1). 

Tab.~\ref{tab:stdresults} summarizes the phase standard deviation $\sigma_\phi$ and the corresponding small-angle QBER estimate $e_\phi\approx \sigma_\phi^2/4$ for each configuration. Without stabilization, the interferometric phase drifts over the full fringe, $[-\frac{\pi}{2},\frac{\pi}{2}]$, and primary-field stabilization alone leaves standard deviation essentially unchanged, because the dominant residual noise is accumulated in the channel. Assuming a uniform distribution, the phase standard deviation should be $\frac{\pi}{\sqrt{12}}\approx0.907$~rad, and we attribute the small discrepancy of the measured deviations in Tab.~\ref{tab:stdresults} to normalization errors from the amplitude measurements taken before and after each measurement. Channel stabilization reduces $\sigma_\phi$ to $\sim\SI{0.05}{\radian}$, and combined laser-channel stabilization keeps it below \SI{0.063}{\radian} across all configurations, corresponding to a phase-noise contribution to QBER below \SI{0.1}{\percent}. We note that in a real implementation, $\sigma_\phi$ could be slightly increased by the fact that the stabilization system and the quantum signal operate at different wavelengths, unlike in our proof of concept.

\begin{table}[t]
\centering
\small
\setlength{\tabcolsep}{2pt}
\begin{ruledtabular}
\resizebox{\textwidth}{!}{%
\begin{tabular}{lccccccc}
Configuration & Lengths & Unstabilized & Laser & Channel & Laser+channel & $e_\phi$ channel & $e_\phi$ laser+channel \\
& $L_{AC}/L_{BC}/L_{AB}$ & $\sigma_\phi$ (rad) & $\sigma_\phi$ (rad) & $\sigma_\phi$ (rad) & $\sigma_\phi$ (rad) & (\%) & (\%) \\
& (km)&&&&&&\\
\colrule
Symmetric spools & 20/20/40 & 0.885 & 0.881 & 0.048 & 0.050 & 0.058 & 0.063 \\
Asymmetric spools& 40/10/50 & 0.880 & 0.926 & 0.050 & 0.063 & 0.063 & 0.099 \\
Deployed links& 70/90/160 & 0.843 & 0.848 & 0.047 & 0.052 & 0.055 & 0.068 \\
Deployed asymmetric links& 0/160/160 & 0.830 & 0.834 & 0.053 & 0.054 & 0.070 & 0.072 \\
\end{tabular}}
\end{ruledtabular}
\caption{Measured phase standard deviations and small angle phase error estimates. The \qber{} estimate $e_\phi\simeq\sigma_\phi^2/4$ is quoted only for stabilized cases with $\sigma_\phi\ll1$. For the unstabilized cases the small angle approximation is not reliable and the entries are left blank.}
\label{tab:stdresults}
\end{table}

\section{Relevance to a complete TF-QKD implementation}
Although we do not run a complete QKD protocol, the measured phase-noise contribution can be used to estimate the achievable finite-key secret key rate (SKR), to predict the performance of a complete implementation. We adopt the SNS-\tfqkd\ protocol with actively odd-parity pairing (AOPP), following the finite-key treatments of Ref.~\cite{Liu2023PRL}, which is described in App.~\ref{app:SKR}.
The rate of generation of secret-key material expressed in bits per transmitted pulse can be expressed as:
\begin{equation}
         R = \frac{1}{N}[n'_1(1-h(e'_{1}) -f_{EC}n'_t h(E'_{Z})]-\gamma'\,,
    \label{eq:randomRhostate}
\end{equation}
where $n'_1$ represents the lower bound of the number of effective-$Z$ events from single-photon pulses, $e'_{1}$ the upper bound of the phase error rate on effective-$Z$ events from single-photon pulses, $f_{EC}$ the inefficiency of error correction, $n_t$  the number of effective-Z events,  $e_{Z}$ the corresponding bit error rate, $N$ the number of transmitted pulses, $\gamma'$ a small corrective term accounting for the failure probability of error correction and secrecy analysis, and $h(x)$ the binary Shannon entropy. The secret key rate in bits per second is then the rate per pulse, $R$, times the sending rate and the duty cycle $d$, which we discuss shortly.

\begin{table}[h]
\caption{Parameters for finite-key SNS-\tfqkd\ projection. The phase-error entry is measured in this work; the remaining values must be matched to the intended quantum implementation.}
\label{tab:skr_parameters}
\begin{tabular}{lc}
\toprule
Parameter & Value\\
\midrule
Attenuation of deployed fibers $\alpha$ & \SI{0.224}{\decibel\per\kilo\metre}\\
SNSPD detector efficiency $\eta_{d_1}$ and $\eta_{d_2}$ & \num{0.91} and \num{0.95}\\
SNSPD dark-count rate $p_D$ & \SI{8}{\hertz}\\
Estimated polarization error $e_\theta$ & \SI{2}{\percent}\\
Error-correction inefficiency $f_{\mathrm{EC}}$ & \num{1.16}\\
Clock rate & \SI{1}{\giga\hertz}\\
Total pulses $N$ & \num{1e12}\\
Security parameters $\epsilon_{\mathrm{cor}},\epsilon_{\mathrm{PA}},\hat{\epsilon}$ & \num{1e-10}, \num{1e-10}, \num{1e-10}\\
\bottomrule
\end{tabular}
\end{table}

The interferometric phase misalignment enters through the intrinsic $X$-basis phase error $e_\phi$ (related to $e'_1$). For the projected stabilized system we use the measured laser-plus-channel values $e_\phi\lesssim0.1\%$ from Tab.~\ref{tab:stdresults}. However, we note that in a full implementation, an auxiliary wavelength would be used to sense and stabilize the phase drifts in the deployed fiber channels. For the auxiliary wavelength to correctly sense the phase drifts of the quantum states, the two sources need to be phase locked, something that can be solved using a fiber frequency reference \cite{hebert_hertz-level_2020}, which could even be the same one used to stabilize the primary laser. Residual phase drifts due to uncommon variations of optical paths between the two wavelengths will, however, couple in at lower Fourier frequencies, thus resulting in a slightly higher phase misalignment error \cite{Clivati2022}. Time-multiplexed reference pulses could be used to compensate the residual drifts, resulting in a lower duty cycle $d$, dependent on the acceptable phase error and on the rate of phase drift. An unstabilized system would thus need a shorter duty cycle, hence further reducing the SKR \cite{bertaina_phase_noise_2024,Clivati2022}. Thus we also add a duty cycle estimation dependent on the time-based phase noise variance to the SKR model, as described in App.~\ref{app:phase}.

\begin{figure}[H]
    \centering
    \includegraphics[width=0.9\linewidth]{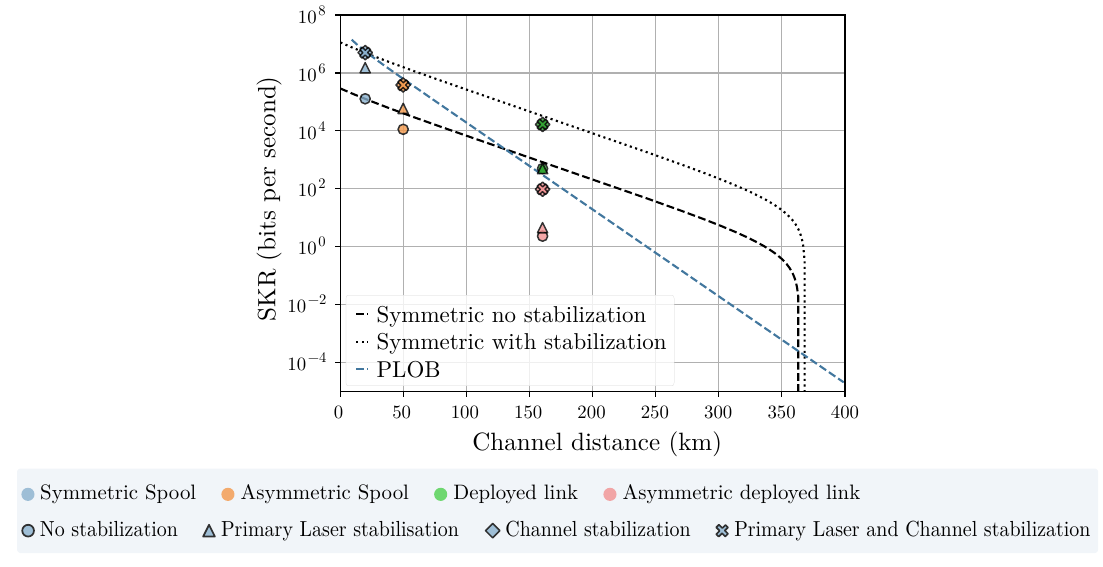}
    \caption{Simulation of SKR over the Alice-Bob channel distance given phase noise of system, for unstabilized ($\circ$), primary laser stabilized ($\times$), channel stabilized ($\diamond$), and primary laser and channel stabilized ($\triangle$) configurations. The dashed/dotted curves show the modeled symmetric system without and with phase stabilization; the dotted curve is the PLOB bound.}
   \label{fig:skr}
\end{figure}

Fig.~\ref{fig:skr} displays the simulated SKR for our experimental configurations, showing an improvement factor of almost \num{100} between stabilized and unstabilized cases. The simulation here assumes that both channels are brought down to the same level of attenuation to maximize interferometric visibility. Thus, asymmetric channels also yield a smaller SKR, since the total loss is higher. We show that for longer distances and in symmetric cases, the predicted SKR is above the PLOB bound, but for asymmetric cases would not. A more complex SKR model with optimized parameters and losses on the shorter arm could be used to produce slightly higher SKRs for these cases. 
The parameters for the simulation are reported in Tab.~\ref{tab:skr_parameters} and were chosen to reflect our experiment. The decoy and signal intensities and probabilities were taken from \cite{Liu2023PRL}. The complete mathematical model is described in App.~\ref{app:SKR}.

\section{Conclusion}
We have developed and characterized an all-fiber phase-control chain intended for deployed \tfqkd in order to address three main sources of phase noise: i) primary-laser frequency fluctuations, ii) relative laser decoherence, and iii) differential-channel-phase drift. In our system a \SI{25}{\metre}-imbalanced fiber interferometer and AOM actuator suppress the in-loop frequency noise of the primary laser, a heterodyne OPLL transfers the optical coherence to a second field, and differential channel phase feedback provides the decisive end-to-end improvement at Charlie. The laser-frequency-stabilization system has a suppression bandwidth of approximately \SI{30}{\kilo\hertz}, limited by an internal laser resonance near \SI{100}{\kilo\hertz}. The laser phase noise at \SI{1}{\kilo\hertz} is reduced by more than three orders of magnitude. Although our passive fiber frequency reference cannot yield the same level of stability as the conventionally used ULE cavity, this level of stability is not needed for TF-QKD, at the tested distances.

Across symmetric and asymmetric spools and deployed fiber configurations, channel stabilization reduces the measured phase standard deviation from \num{0.830} -- \SI{0.885}{\radian} to \num{0.047} -- \SI{0.053}{\radian}. With both primary-laser and channel stabilization enabled, the residual is \num{0.050} -- \SI{0.063}{\radian}, corresponding to an intrinsic $X$-basis phase error not larger than approximately \SI{0.10}{\percent}. Spectral analysis shows that channel noise, rather than a free-running primary laser, limits the long-term variance in the tested configurations. At large path-length mismatch, primary-laser frequency noise is converted into differential phase noise as expected; the primary laser stabilization suppresses this contribution below approximately \SI{80}{\kilo\hertz}, but the \SI{100}{\kilo\hertz} resonance couples into the combined stabilization loop and prevents a corresponding reduction of the integrated standard deviation.

The next step toward deployment of \tfqkd is to extend the suppression bandwidth of the primary laser stabilization beyond the internal resonance near \SI{100}{\kilo\hertz}, and thereby recover the integrated improvement at large path-length mismatch. This requires a laser whose frequency-tuning response is free of such resonances up to higher Fourier frequencies, which is beyond the scope of this work. With such a laser, tests over links of hundreds of kilometers should reveal the benefit of primary-laser stabilization, since larger length differences between the two links convert more primary-laser frequency noise into differential phase noise. Eventually, the system's performance should also be tested with the phase reference multiplexed in wavelength with the quantum signals. A complete \tfqkd\ experiment would then allow the measured phase error to be converted into a secret key rate.

\begin{acknowledgments}
This work is supported by the project “DIGITAL-2022-QCI-02-DEPLOY-NATIONAL” (Project number: 101113375 - NQCIS National Quantum Communication Infrastructure in Sweden) funded by the European Union together with Vinnova and the Wallenberg Centre for Quantum Technology (WACQT). HK and VBA would additionally like to acknowledge the support from the Swedish Research Council (VR starting grant 2023-0519), G{\"o}ran Gustafsson Prize for early career researchers.
The authors declare no competing interests. 
\end{acknowledgments}

\bibliography{Bibliography}

@inproceedings{Bennett1984,
author={Bennett, C. H. and Brassard, G.},
title={Quantum cryptography: Public key distribution and coin tossing},
booktitle={Proceedings of the IEEE International Conference on Computers, Systems, and Signal Processing},
address={Bangalore, India},
year={1984},
pages={175--179}
}

@article{Ekert1991,
author={Ekert, A. K.},
title={Quantum cryptography based on Bell's theorem},
journal={Physical Review Letters},
year={1991},
volume={67},
pages={661--663},
doi={10.1103/PhysRevLett.67.661},
url={https://doi.org/10.1103/PhysRevLett.67.661}
}

@article{Gisin2002,
author={Gisin, N. and Ribordy, G. and Tittel, W. and Zbinden, H.},
title={Quantum cryptography},
journal={Reviews of Modern Physics},
year={2002},
volume={74},
pages={145--195},
doi={10.1103/RevModPhys.74.145},
url={https://doi.org/10.1103/RevModPhys.74.145}
}

@article{Scarani2009,
author={Scarani, V. and Bechmann-Pasquinucci, H. and Cerf, N. J. and Du{\v{s}}ek, M. and L{\"u}tkenhaus, N. and Peev, M.},
title={The security of practical quantum key distribution},
journal={Reviews of Modern Physics},
year={2009},
volume={81},
pages={1301--1350},
doi={10.1103/RevModPhys.81.1301},
url={https://doi.org/10.1103/RevModPhys.81.1301}
}

@article{Lo2014,
author={Lo, H.-K. and Curty, M. and Tamaki, K.},
title={Secure quantum key distribution},
journal={Nature Photonics},
year={2014},
volume={8},
number={8},
pages={595--604},
doi={10.1038/nphoton.2014.149},
url={https://doi.org/10.1038/nphoton.2014.149}
}

@article{Xu2020RMP,
author={Xu, F. and Ma, X. and Zhang, Q. and Lo, H.-K. and Pan, J.-W.},
title={Secure quantum key distribution with realistic devices},
journal={Reviews of Modern Physics},
year={2020},
volume={92},
pages={025002},
doi={10.1103/RevModPhys.92.025002},
url={https://doi.org/10.1103/RevModPhys.92.025002}
}

@article{Pirandola2020AOP,
author={Pirandola, S. and others},
title={Advances in quantum cryptography},
journal={Advances in Optics and Photonics},
year={2020},
volume={12},
number={4},
pages={1012--1236},
doi={10.1364/AOP.361502},
url={https://doi.org/10.1364/AOP.361502}
}

@article{Pirandola2017PLOB,
author={Pirandola, S. and Laurenza, R. and Ottaviani, C. and Banchi, L.},
title={Fundamental limits of repeaterless quantum communications},
journal={Nature Communications},
year={2017},
volume={8},
pages={15043},
doi={10.1038/ncomms15043},
url={https://doi.org/10.1038/ncomms15043}
}

@article{Lucamarini2018,
author={Lucamarini, M. and Yuan, Z. L. and Dynes, J. F. and Shields, A. J.},
title={Overcoming the rate--distance limit of quantum key distribution without quantum repeaters},
journal={Nature},
year={2018},
volume={557},
pages={400--403},
doi={10.1038/s41586-018-0066-6},
url={https://doi.org/10.1038/s41586-018-0066-6}
}

@article{Ma2018PMQKD,
author={Ma, X. and Zeng, P. and Zhou, H.},
title={Phase-matching quantum key distribution},
journal={Physical Review X},
year={2018},
volume={8},
pages={031043},
doi={10.1103/PhysRevX.8.031043},
url={https://doi.org/10.1103/PhysRevX.8.031043}
}

@article{Wang2018SNS,
author={Wang, X.-B. and Yu, Z.-W. and Hu, X.-L.},
title={Twin-field quantum key distribution with large misalignment error},
journal={Physical Review A},
year={2018},
volume={98},
pages={062323},
doi={10.1103/PhysRevA.98.062323},
url={https://doi.org/10.1103/PhysRevA.98.062323}
}

@article{Curty2019,
author={Curty, M. and Azuma, K. and Lo, H.-K.},
title={Simple security proof of twin-field type quantum key distribution protocol},
journal={npj Quantum Information},
year={2019},
volume={5},
pages={64},
doi={10.1038/s41534-019-0175-6},
url={https://doi.org/10.1038/s41534-019-0175-6}
}

@article{Yu2019SNSPractice,
author={Yu, Z.-W. and Hu, X.-L. and Jiang, C. and Xu, H. and Wang, X.-B.},
title={Sending-or-not-sending twin-field quantum key distribution in practice},
journal={Scientific Reports},
year={2019},
volume={9},
pages={3080},
doi={10.1038/s41598-019-39225-y},
url={https://doi.org/10.1038/s41598-019-39225-y}
}

@article{Jiang2019SNSSecurity,
author={Jiang, C. and Yu, Z.-W. and Hu, X.-L. and Wang, X.-B.},
title={Unconditional security of sending or not sending twin-field quantum key distribution with finite pulses},
journal={Physical Review Applied},
year={2019},
volume={12},
pages={024061},
doi={10.1103/PhysRevApplied.12.024061},
url={https://doi.org/10.1103/PhysRevApplied.12.024061}
}

@article{Xu2020AOPP,
author={Xu, H. and Yu, Z.-W. and Jiang, C. and Hu, X.-L. and Wang, X.-B.},
title={Sending-or-not-sending twin-field quantum key distribution: Breaking the direct transmission key rate},
journal={Physical Review A},
year={2020},
volume={101},
pages={042330},
doi={10.1103/PhysRevA.101.042330},
url={https://doi.org/10.1103/PhysRevA.101.042330}
}

@article{Jiang2020Zigzag,
author={Jiang, C. and Hu, X.-L. and Xu, H. and Yu, Z.-W. and Wang, X.-B.},
title={Zigzag approach to higher key rate of sending-or-not-sending twin field quantum key distribution with finite-key effects},
journal={New Journal of Physics},
year={2020},
volume={22},
pages={053048},
doi={10.1088/1367-2630/ab81b7},
url={https://doi.org/10.1088/1367-2630/ab81b7}
}

@article{Hu2022Universal,
author={Hu, X.-L. and Jiang, C. and Yu, Z.-W. and Wang, X.-B.},
title={Universal approach to sending-or-not-sending twin field quantum key distribution},
journal={Quantum Science and Technology},
year={2022},
volume={7},
pages={045031},
doi={10.1088/2058-9565/ac8e90},
url={https://doi.org/10.1088/2058-9565/ac8e90}
}

@article{Wang2019PRX,
author={Wang, S. and He, D.-Y. and Yin, Z.-Q. and Lu, F.-Y. and Cui, C.-H. and Chen, W. and Zhou, Z. and Guo, G.-C. and Han, Z.-F.},
title={Beating the fundamental rate-distance limit in a proof-of-principle quantum key distribution system},
journal={Physical Review X},
year={2019},
volume={9},
pages={021046},
doi={10.1103/PhysRevX.9.021046},
url={https://doi.org/10.1103/PhysRevX.9.021046}
}

@article{Minder2019,
author={Minder, M. and Pittaluga, M. and Roberts, G. L. and Lucamarini, M. and Dynes, J. F. and Yuan, Z. L. and Shields, A. J.},
title={Experimental quantum key distribution beyond the repeaterless secret key capacity},
journal={Nature Photonics},
year={2019},
volume={13},
pages={334--338},
doi={10.1038/s41566-019-0377-7},
url={https://doi.org/10.1038/s41566-019-0377-7}
}

@article{Chen2020PRL,
author={Chen, J.-P. and others},
title={Sending-or-not-sending with independent lasers: Secure twin-field quantum key distribution over {509 km}},
journal={Physical Review Letters},
year={2020},
volume={124},
pages={070501},
doi={10.1103/PhysRevLett.124.070501},
url={https://doi.org/10.1103/PhysRevLett.124.070501}
}

@article{Fang2020,
author={Fang, X.-T. and others},
title={Implementation of quantum key distribution surpassing the linear rate-transmittance bound},
journal={Nature Photonics},
year={2020},
volume={14},
pages={422--425},
doi={10.1038/s41566-020-0599-8},
url={https://doi.org/10.1038/s41566-020-0599-8}
}

@article{Liu2021Field,
author={Liu, H. and others},
title={Field test of twin-field quantum key distribution through sending-or-not-sending over {428 km}},
journal={Physical Review Letters},
year={2021},
volume={126},
pages={250502},
doi={10.1103/PhysRevLett.126.250502},
url={https://doi.org/10.1103/PhysRevLett.126.250502}
}

@article{Chen2021Deployed,
author={Chen, J.-P. and others},
title={Twin-field quantum key distribution over a {511 km} optical fibre linking two distant metropolitan areas},
journal={Nature Photonics},
year={2021},
volume={15},
pages={570--575},
doi={10.1038/s41566-021-00828-5},
url={https://doi.org/10.1038/s41566-021-00828-5}
}

@article{Pittaluga2021DualBand,
author={Pittaluga, M. and Minder, M. and Lucamarini, M. and Sanzaro, M. and Woodward, R. I. and Li, M.-J. and Yuan, Z. and Shields, A. J.},
title={{600 km} repeater-like quantum communications with dual-band stabilization},
journal={Nature Photonics},
year={2021},
volume={15},
pages={530--535},
doi={10.1038/s41566-021-00811-0},
url={https://doi.org/10.1038/s41566-021-00811-0}
}

@article{Wang2022NatPhotonics,
author={Wang, S. and others},
title={Twin-field quantum key distribution over {830 km} fibre},
journal={Nature Photonics},
year={2022},
volume={16},
pages={154},
doi={10.1038/s41566-021-00928-2},
url={https://doi.org/10.1038/s41566-021-00928-2}
}

@article{Chen2022Vibration,
author={Chen, J.-P. and others},
title={Quantum key distribution over {658 km} fiber with distributed vibration sensing},
journal={Physical Review Letters},
year={2022},
volume={128},
pages={180502},
doi={10.1103/PhysRevLett.128.180502},
url={https://doi.org/10.1103/PhysRevLett.128.180502}
}

@article{Liu2023PRL,
author={Liu, Y. and others},
title={Experimental twin-field quantum key distribution over {1000 km} fiber distance},
journal={Physical Review Letters},
year={2023},
volume={130},
pages={210801},
doi={10.1103/PhysRevLett.130.210801},
url={https://doi.org/10.1103/PhysRevLett.130.210801}
}

@article{Clivati2022,
author={Clivati, C. and others},
title={Coherent phase transfer for real-world twin-field quantum key distribution},
journal={Nature Communications},
year={2022},
volume={13},
pages={157},
doi={10.1038/s41467-021-27808-1},
url={https://doi.org/10.1038/s41467-021-27808-1}
}

@article{bertaina_phase_noise_2024,
author = {Bertaina, Gianluca and Clivati, Cecilia and Donadello, Simone and Liorni, Carlo and Meda, Alice and Virzì, Salvatore and Gramegna, Marco and Genovese, Marco and Levi, Filippo and Calonico, Davide and Dispenza, Massimiliano and Degiovanni, Ivo Pietro},
title = {Phase Noise in Real-World Twin-Field Quantum Key Distribution},
journal = {Advanced Quantum Technologies},
volume = {7},
number = {6},
pages = {2400032},
doi = {https://doi.org/10.1002/qute.202400032},
url = {https://advanced.onlinelibrary.wiley.com/doi/abs/10.1002/qute.202400032},
eprint = {https://advanced.onlinelibrary.wiley.com/doi/pdf/10.1002/qute.202400032},
year = {2024}
}

@article{kefelian_ultra_2009,
    title = {Ultra low frequency noise laser by locking to an optical fiber delay line},
    volume = {34},
    issn = {0146-9592, 1539-4794},
    url = {http://arxiv.org/abs/0901.4856},
    doi = {10.1364/OL.34.000914},
    number = {7},
    urldate = {2024-09-02},
    journal = {Optics Letters},
    author = {Kéfélian, Fabien and Jiang, Haifeng and Lemonde, Pierre and Santarelli, Giorgio},
    month = apr,
    year = {2009},
    note = {arXiv:0901.4856 [physics]},
    pages = {914},
}

@article{hebert_hertz-level_2020,
    title = {Hertz-level frequency comparisons between diverse color lasers without a frequency comb},
    volume = {45},
    copyright = {© 2020 Optical Society of America},
    issn = {1539-4794},
    url = {https://opg.optica.org/ol/abstract.cfm?uri=ol-45-15-4196},
    doi = {10.1364/OL.394572},
    number = {15},
    urldate = {2024-09-10},
    journal = {Optics Letters},
    publisher = {Optica Publishing Group},
    author = {Hébert, Nicolas Bourbeau and Hilton, Ashby P. and Light, Philip S. and Luiten, Andre N.},
    month = aug,
    year = {2020},
    pages = {4196--4199},
}

@article{briegel_quantum_repeaters,
  title = {Quantum Repeaters: The Role of Imperfect Local Operations in Quantum Communication},
  author = {Briegel, H.-J. and D\"ur, W. and Cirac, J. I. and Zoller, P.},
  journal = {Phys. Rev. Lett.},
  volume = {81},
  issue = {26},
  pages = {5932--5935},
  numpages = {0},
  year = {1998},
  month = {Dec},
  publisher = {American Physical Society},
  doi = {10.1103/PhysRevLett.81.5932},
  url = {https://link.aps.org/doi/10.1103/PhysRevLett.81.5932}
}

@misc{chen_twin-field_2023,
    title = {Twin-field quantum key distribution with local frequency reference},
    url = {http://arxiv.org/abs/2310.18292},
    urldate = {2023-10-31},
    publisher = {arXiv},
    author = {Chen, Jiu-Peng and Zhou, Fei and Zhang, Chi and Jiang, Cong and Chen, Fa-Xi and Huang, Jia and Li, Hao and You, Li-Xing and Wang, Xiang-Bin and Liu, Yang and Zhang, Qiang and Pan, Jian-Wei},
    month = oct,
    year = {2023},
    note = {arXiv:2310.18292 [quant-ph]},
}

@article{sun_practical_2013,
  title = {Practical decoy-state measurement-device-independent quantum key distribution},
  author = {Sun, Shi-Hai and Gao, Ming and Li, Chun-Yan and Liang, Lin-Mei},
  journal = {Phys. Rev. A},
  volume = {87},
  issue = {5},
  pages = {052329},
  numpages = {5},
  year = {2013},
  month = {May},
  publisher = {American Physical Society},
  doi = {10.1103/PhysRevA.87.052329},
  url = {https://link.aps.org/doi/10.1103/PhysRevA.87.052329}
}

@article{Sheard2006,
author = {Benjamin S. Sheard and Malcolm B. Gray and David E. McClelland},
journal = {Appl. Opt.},
number = {33},
pages = {8491--8499},
publisher = {Optica Publishing Group},
title = {High-bandwidth laser frequency stabilization to a fiber-optic delay line},
volume = {45},
month = {Nov},
year = {2006},
url = {https://opg.optica.org/ao/abstract.cfm?URI=ao-45-33-8491},
doi = {10.1364/AO.45.008491},
}

@article{liu_experimental_2023,
  title = {Experimental {Twin}-{Field} {Quantum} {Key} {Distribution} over 1000 km {Fiber} {Distance}},
  volume = {130},
  url = {https://link.aps.org/doi/10.1103/PhysRevLett.130.210801},
  doi = {10.1103/PhysRevLett.130.210801},
  number = {21},
  urldate = {2023-10-19},
  journal = {Physical Review Letters},
  publisher = {American Physical Society},
  author = {Liu, Yang and Zhang, Wei-Jun and Jiang, Cong and Chen, Jiu-Peng and Zhang, Chi and Pan, Wen-Xin and Ma, Di and Dong, Hao and Xiong, Jia-Min and Zhang, Cheng-Jun and Li, Hao and Wang, Rui-Chun and Wu, Jun and Chen, Teng-Yun and You, Lixing and Wang, Xiang-Bin and Zhang, Qiang and Pan, Jian-Wei},
  month = may,
  year = {2023},
  pages = {210801},
}

@article{hafner_8_2015,
  title = {$8\times 10^{-17}$ fractional laser frequency instability with a long room-temperature cavity},
  volume = {40},
  copyright = {© 2015 Optical Society of America},
  issn = {1539-4794},
  url = {https://opg.optica.org/ol/abstract.cfm?uri=ol-40-9-2112},
  doi = {10.1364/OL.40.002112},
  number = {9},
  urldate = {2026-10-29},
  journal = {Optics Letters},
  publisher = {Optica Publishing Group},
  author = {Häfner, Sebastian and Falke, Stephan and Grebing, Christian and Vogt, Stefan and Legero, Thomas and Merimaa, Mikko and Lisdat, Christian and Sterr, Uwe},
  month = may,
  year = {2015},
  pages = {2112--2115},
}

@Article{Rees_2022,
AUTHOR = {Rees, Emily Rose and Wade, Andrew R. and Sutton, Andrew J. and McKenzie, Kirk},
TITLE = {Absolute Frequency Readout of Cavity against Atomic Reference},
JOURNAL = {Remote Sensing},
VOLUME = {14},
YEAR = {2022},
NUMBER = {11},
ARTICLE-NUMBER = {2689},
URL = {https://www.mdpi.com/2072-4292/14/11/2689},
ISSN = {2072-4292},
DOI = {10.3390/rs14112689}
}
\appendix
\section{Phase reconstruction and duty cycle}\label{app:phase}

We consider a system in which key generation is interrupted to perform phase stabilization, and we refer to the fraction of time dedicated to key generation as the duty-cycle.
To calculate its effect, we focus on the phase noise variance.

In order to study the phase variance (or standard deviation) changing over time $\tau$, we calculate the averaged time-dependent variance. For a certain time $\tau$, the phase-time data is divided into subsets of length $\tau$ consisting of $N$ phase samples. The phase variance is computed (without any detrending) for each subset and then averaged over all the subsets
\begin{equation}
    \sigma_\phi^2(\tau) =\overline{\bigg(\frac{1}{N-1}\sum_{j=1}^N(\varphi_j-\bar{\varphi})^2\bigg)}_{\tau} 
\end{equation}

From this we can derive the time dependence of the phase error rate $e_{\phi}$.
\begin{equation}
    e_\phi(\tau) =\frac{1-e^{-\sigma_\phi^2(\tau)/2}}{2}\approx \sigma_\phi^2(\tau)/4
\end{equation}
Then, if we set a threshold value for $e_\phi$, we can find the time $\tau$ that the system takes to reach it, which is the time dedicated to key generation. Hence, the duty cycle is defined as $d=\frac{\tau}{\tau+\tau_c}$, with $\tau_c$  being the calibration time, which was set to be \SI{1}{\milli \second} \cite{bertaina_phase_noise_2024}.

\section{Secondary laser stabilization}\label{app:OPLL}
\begin{figure}[h]
    \centering
    \includegraphics[width=0.95\textwidth]{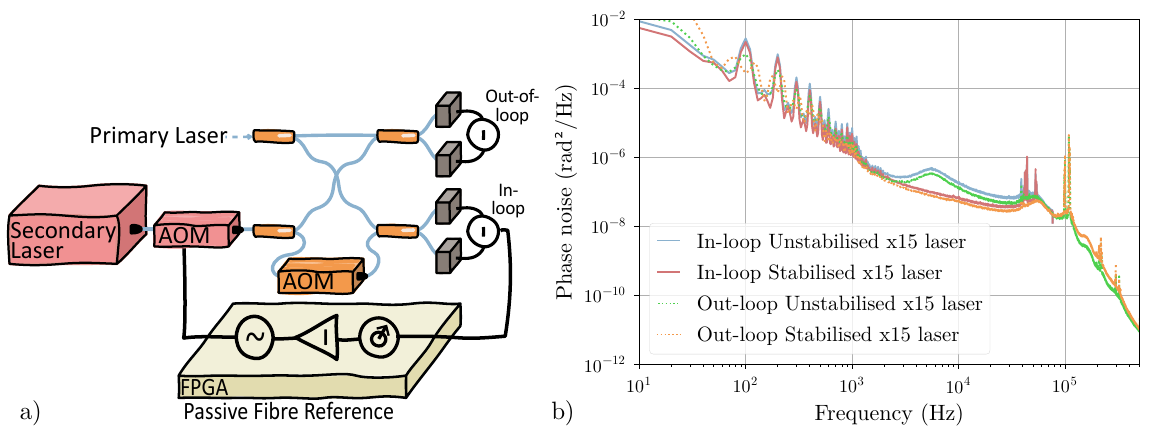}
    \caption{Out-of loop and in-loop phase noise power spectral density of optically phase locked e15 laser beaten with stabilized and unstabilized x15 laser.}
    \label{fig:psd_opll}
\end{figure}

As in the primary laser stabilization system, an AOM serves as the actuator for the OPLL that locks the secondary laser. A fraction of the primary light, delivered via either fiber spool or deployed fiber is combined with the secondary output on a fiber coupler, and the resulting heterodyne beat note is detected on a fast photodiode. A second AOM, driven at \SI{110}{\mega\hertz}, introduces a frequency shift of the secondary arm so that the resulting beat note appears at a convenient radio frequency for heterodyne phase detection. This beat note is compared with a stable RF reference in the FPGA and the resulting error signal is filtered and fed back to the AOM, closing the loop. Using the AOM directly as the loop actuator removes the need for a voltage-controlled oscillator and yields a compact all-fiber implementation while preserving the loop bandwidth required for coherent interference.
Fig.~\ref{fig:psd_opll} visualizes the phase noise power spectral density of the beat note between the lasers, with and without stabilizing the primary laser. Here the in-loop measurement represents the beat-note measurement used as the error signal in the feedback loop while the out-of-loop measurement is taken with separate pair of photodetectors. The \SI{100}{\hertz} ripple is attributed to harmonics of a \SI{50}{\hertz} grounding loop.

The OPLL servo has a bandwidth of \SI{50}{\kilo\hertz} which, similar to the primary laser frequency stabilization, was chosen in order to avoid noise amplification of the laser resonance. The spectrum of the locked beat note reaches $\sim\SI{1.4e-6}{\radian\squared\per\hertz}$ at \SI{1}{\kilo\hertz}.

\section{Secret key rate model}\label{app:SKR}

The sending-not-sending TF-QKD protocol was first proposed in 2018 \cite{Wang2018SNS} and was further improved in subsequent years \cite{Yu2019SNSPractice,Xu2020AOPP, Jiang2020Zigzag}. Compared to the pure phase-encoding-based original protocol, the bit information is encoded in sending or not-sending a state, which makes it more resistant to phase misalignment and noise. Only the pulses used to check for attacks are phase-encoded.
The simulation of the achievable SKR in this manuscript follows the SNS-TF-QKD protocol with three intensity levels and the addition of AOPP to reduce bit-flip errors, as described in \cite{liu_experimental_2023}.
The protocol runs as follows.
\begin{enumerate}
    \item The two users Alice and Bob choose, independently of each other, a state,  $v, x$ or $y$, with probability  $p_v,p_x,$ and $p_y=1-p_v-p_x$. 
    \item If Alice (Bob) chooses $y$, the signal state, she (he) prepares an optical pulse in the coherent state $|\sqrt{\mu_y}e^{i\phi'}\rangle$, applies phase randomization and sends it. If she (he) chooses $v$, she (he) prepares the vacuum state and hence sends nothing. These two states correspond to a bit value  $b_{A}$ = 1 and $b_{A}$ = 0  ($b_{B}$ = 0 and $b_{B}$ = 1). If she (he) chooses $x$, she (he) prepares and sends the decoy state, i.e. an optical pulse in a coherent state $|\sqrt{\mu_x}e^{i\phi'}\rangle$.
    \item The transmitted pulses travel from Alice (Bob) to the central node Charlie through optical fibers with transmittance $\eta_{A(B)}$. At the central node the states are interfered at a 50:50 beam splitter and the interference outcome is detected by two single-photon detectors, $D_0$ and $D_1$. 
    \item After $N$ signals have been sent,  Charlie announces the measurement results to Alice and Bob. Only time windows where one detector clicked are counted as effective time widows or effective events, and other events are discarded.
    \item The two users publicly announce the position of windows where $x$ states were chosen. Effective events for which both Alice and Bob chose $x$ are labeled effective-$X$ events. Effective events for which neither Alice nor Bob chose $x$ are called effective-$Z$ events.
    From the latter, Alice and Bob form key strings $Z_A$ ($Z_B$) with the bit information.
    \item Applying AOPP, Bob groups his bits two by two keeping odd-parity, obtaining $n_g = \min(n_{t0}, n_{t1})$ pairs (where $n_{t0}$ and $n_{t1}$ are the number of \num{0} and \num{1} bits in $Z_B$). Bob announces the position of the pairs. Alice selects the same pairs in $Z_A$ and announces which have odd parity. We indicate the number of these pairs as $n_t$.
    \item For each pair that has odd-parity both at Alice and Bob, they keep one bit (in a pre-agreed position for each pair) and perform the error correction procedure to correct the errors. All other bits are discarded from the strings, but their numbers are still counted for the decoy-state analysis.
    \item For effective time windows where both choose $x$ states, the phase choices $\theta_{A(B)}$ are announced and the users select those that follow the criterium:
    \begin{align}
        1-|\cos(\theta_A-\theta_B-\psi_{AB})|\leq\lambda
    \end{align}
    where $\psi_{AB}$ an arbitrary value, and $\lambda$ a positive small value. For the decoy state analysis, we denote the number of sent pulses that respect the above criterium $N_x$.
    \item Within the $N_x$ events, some are considered erroneous, because the wrong detector clicked (since the phase difference is either close to \num{0} or $\pi$, the expected detector can be predicted). We call $m_x$ the number of such erroneous effective events.
    \item Using the information that Alice and Bob published and Charlie's data on which detector clicked, they calculate the secret key rate and apply privacy amplification to their raw strings to produce the final secret keys.
\end{enumerate}

In what follows, we describe how to calculate the secret key rate from the experimental results.
The asymptotic secret key rate per transmitted pulse can be written as:
\begin{equation}
         R = \frac{1}{N}[n'_1(1-h(e'_{1}) -f_{EC}n'_t h(E'_{Z})]\,.
    \label{eq:randomRhostate}
\end{equation}
In this expression, $n'_1$ represents the lower bound of the number of effective-$Z$ events from single-photon pulses, $e'_{1}$ the upper bound of the phase error rate on effective-$Z$ events from single-photon pulses, $f_{EC}$ the inefficiency of error correction (which we set to \num{1.16} in our simulations), $n_t$  the number of effective-Z events,  $e_{Z}$ the corresponding bit error rate, and $h(x)$ the binary Shannon entropy.

$n'_1$ is is defined as:
\begin{equation}
    n'_1 = \frac{n_{10} n_{01}}{n_{t1} n_{t0}} n_g\,,
\end{equation}
where, as specified above, $n_{t0}$ and $n_{t1}$ are the number of bits \num{0} and bits \num{1} in $Z_B$ respectively. $n_{10}$ and $n_{01}$ are the lower bounds of the expected values of the \num{1} and \num{0} bits from single-photon pulses:
\begin{equation}
    \begin{aligned}
        n_{10} &= Np_{v}p_{y}\mu_{y} e^{-\mu_{y}} s_{10}\,,\\
        n_{01} &= Np_{v}p_{y}\mu_{y} e^{-\mu_{y}} s_{01}\,.
    \end{aligned}
\end{equation}

In turn, $s_{10}$ and $s_{01}$ are the detection probabilities for single-photon pulses given that Alice sends and Bob does not, or viceversa, respectively: 
\begin{equation}
    \begin{aligned}
        s_{01} = \frac{\mu_{y}^2 e^{\mu_{x}} S_{vx} - \mu_{x}^2 e^{\mu_{y}} S_{vy} - (\mu_{y}^2 -\mu_{x}^2) S_{vv}}{\mu_{y} \mu_{x} (\mu_{y}-\mu_{x})}\,,\\
        s_{10} = \frac{\mu_{y}^2 e^{\mu_{x}} S_{xv} - \mu_{x}^2 e^{\mu_{y}} S_{yv} - (\mu_{y}^2 -\mu_{x}^2) S_{vv}}{\mu_{y} \mu_{x} (\mu_{y}-\mu_{x})}\,.
    \end{aligned}
\end{equation}

The probability of an effective event given that Alice and Bob have chosen states $l$ and $r$, respectively, is calculated as $S_{lr} = \frac{n_{lr}}{N p_l p_r}$, with $n_{lr}$ being the number of effective events corresponding to the choice.
In practice, Alice and Bob measure $S_{lr}$ by disclosing a portion of their choices, whereas we can estimate them as \cite{sun_practical_2013, bertaina_phase_noise_2024}:
\begin{equation}
    \begin{aligned}
        S_{lr} = 1 - (1-p_D)e^{-\eta_A \mu_l - \eta_B \mu_r}\,,
    \end{aligned}
\end{equation}
where $p_D$ is the probability of a dark event.

Going back to the terms in Eq.~\eqref{eq:randomRhostate}, $e'_1$ is the upper bound of the phase error rate for single-photon pulses after AOPP:
\begin{equation}
    \begin{aligned}
        e'_1=2e_{1}(1-e_{1})\,,
    \end{aligned}
\end{equation}
where $e_1$ is:
\begin{equation}
    \begin{aligned}
        e_1 = \frac{T_x - e^{-2\mu_x}S_{vv}/2}{2\mu_xe^{-2\mu_x}s_{1}}\,.
    \end{aligned}
\end{equation}
Here, $T_x$ is the error rate for effective-$X$ events:
\begin{equation}
    T_x = \sum_{i,j=0}^\infty e_{ij}Y_{ij}\frac{\mu_x^i\mu_x^j}{i!j!}e^{-2\mu_x} = 
    \frac{p_D}{2} + (e_{\varphi}+e_{\theta})(1-e^{-(\eta_A+\eta_B)\mu_x})\,,
\end{equation}
where $e_{\varphi}$ and $e_{\theta}$ are error contributions due to phase and polarization fluctuations.
Assuming these follow normal distributions with standard deviations $\sigma_\varphi$ and $\sigma_\theta$, the contributions are calculated as:
\begin{equation}
    e_{\varphi,\theta} = \frac{1-e^{-\sigma_{\varphi,\theta}^2/2}}{2}\approx \frac{\sigma_{\varphi,\theta}^2}{4}\,.
\end{equation}

To simulate effective-$Z$ events (those in which both Alice and Bob choose either $v$ or $y$), we first consider what happens before AOPP.
Events can be divided into four groups:
\begin{itemize}
    \item $c_0$: Alice chooses $v$, Bob chooses $y$, hence both have a 0 in the string;
    \item $c_1$: Alice chooses $y$, Bob chooses $v$, hence both have a 1 in the string;
    \item $D$: Alice and Bob both choose $y$, hence they have a mismatch in the string;
    \item $V$: Alice and Bob both choose $v$, hence they have a mismatch in the string.
\end{itemize}

The number of events in each group can be found as:
\begin{equation}
    \begin{aligned}
     n_{c0} &= N p_{v} p_{y}S_{v y}\,, \\
     n_{c1} &= N p_{y} p_{v}S_{y v}\,, \\
     n_{V} &= N p_{v} p_{v}S_{v v}\,, \\
     n_{D} &= N p_{y} p_{y}S_{y y}\,. \\  
    \end{aligned}
\end{equation}

Hence, the number of zeros and ones in $Z_B$ are:
\begin{equation}
    \begin{aligned}
     n_{t0} &= n_{c0} + n_{D}\,, \\
     n_{t1} &= n_{c1} + n_{V}\,. \\
    \end{aligned}
\end{equation}

Therefore, the number of odd-parity pairs that Bob can create is $n_g = \min(n_{t1},n_{t0})$.
After parity check, there are two possible types of pairs:
\begin{itemize}
    \item Those formed by a bit from $c_0$ and a bit from $c_1$ (in any order);
    \item Those formed by a bit from $D$ and a bit from $V$ (in any order).
\end{itemize}
Other combinations do not yield odd parity at both Alice and Bob.

The total number pairs in each group is estimated as:
\begin{equation}
    \begin{aligned}
     n_{c0c1+c1c0} = \frac{n_{c0}n_{c1}}{n_{t1}n_{t0}}n_g\,, \\
     n_{VD+DV} = \frac{n_{D}n_{V}}{n_{t1}n_{t0}}n_g\,.
    \end{aligned}
\end{equation}

From this we get the new number of effective Z events $n'_t$ and the corresponding error rate $E'_t$:
\begin{equation}
    \begin{aligned}
        n'_t &= n_{c0c1+c1c0}+n_{VD+DV}\,, \\
        E'_t &= \frac{n_{VD+DV}}{n'_t}\,.
    \end{aligned}
\end{equation}
We note that in a real experiment, Alice and Bob find the precise values of these final parameters during sifting and error correction, without probabilistic estimations.

This concludes the definition of terms in Eq.~\eqref{eq:randomRhostate}.
To extend the analysis to the finite-statistics case, we again use Ref.~\cite{liu_experimental_2023} and express the rate as:
\begin{equation}
     R_f = \frac{1}{N}[n'_1(1-h(e^{'ph}_{1}) -f_{EC}n'_t h(E'_{Z})] - \gamma' \,.
    \label{eq:randomRhostatefinite}
\end{equation}

The estimation of $n'_1$ is modified as follows:
\begin{equation}
    \begin{aligned}
         n_1'&=2\varphi^L\left(n_{min}\left(1-\frac{n_{min}}{2n_1^r}\right)\right)\,, \\
         n_{min}&=\min(n_{01}',n_{10}')\,, \\
         n_{01}' &= 2n_1^r\left(\frac{\varphi^L(u n_{01})}{n_1} - \sqrt{-\frac{\ln\epsilon}{2n_1^r} } \right)\,, \\
         n_{10}' &= 2n_1^r\left(\frac{\varphi^L(u n_{10})}{n_1} - \sqrt{-\frac{\ln\epsilon}{2n_1^r} } \right)\,, \\
         u&= \frac{n_g}{2n_{odd}}\,, \\
         n_1^r &= \varphi^L \left(\frac{n_1^2}{2un_t}\right)\,, \\
         n_1 &= \varphi^L(u n_{10})+\varphi^L(u n_{01})\,,
    \end{aligned}
    \label{eq:n1_finit}
\end{equation}
where $\varphi^L$ is the lower Chernoff bound (see below), $n_{odd}$ is the number of odd-parity pairs that would be obtained with random pairing ($n_{odd} = \frac{n_{t0}n_{t1}}{n_{t0}+n_{t1}}$) and $\epsilon$ the failure probability of parameter estimation.

Similarly, the estimation of $e'_1$ changes as:
\begin{equation}
    \begin{aligned}
    e'_1& = \frac{2 \varphi^U\left((n_1^r-r)e_\tau(1-e_\tau)\right) +2r}{n_1'}\,, \\
    e_\tau &=\frac{\varphi^U\left(2n_1^r e_1\right)}{2n_1^r -r}\,, \\
    r &= \frac{n_1}{n_1-2n_1^r}\ln\left(\frac{3(n_1-2n_1^r)^2}{\epsilon}\right)\,.
    \end{aligned}
\end{equation}

The extra term $\gamma'$ is:
\begin{equation}
    \gamma' = \frac{1}{N}\left(2\log_2\frac{2}{\epsilon_{cor}}+4\log_2\frac{1}{\sqrt{2}\epsilon_{PA}\hat{\epsilon}} + 2\log_2(n_t +n_{vv}-n_{yy})\right)\,,
\end{equation}
where $\varphi^U$ is the upper Chernoff bound (see below), $\epsilon_{cor}$ is the failure probability of error correction,
$\epsilon_{PA}$ is the failure probability of privacy amplification, $\hat{\epsilon}$
is the coefficient while using the chain rules of smooth
min- and max- entropy, and $ 2\log_2(n_t +n_{vv}-n_{yy})$ is
the extra cost of the decoy state analysis \cite{Hu2022Universal}.

Given the failure probability of the parameter estimation $\epsilon$, the upper and lower Chernoff bounds on a quantity $x$ are written as:
\begin{equation}
    \begin{aligned}
        \varphi^U(x) &= x + \frac12 \ln\left(\frac{1}{\epsilon}\right) + \frac12\sqrt{8x\ln\left(\frac{1}{\epsilon}\right) + \ln^2\left(\frac{1}{\epsilon}\right)}\,, \\
        \varphi^{L}(x) &= x - \sqrt{2x\ln\left(\frac{1}{\epsilon}\right)}\,.
    \end{aligned}
\end{equation}

\end{document}